\documentclass[
superscriptaddress,
preprint,
 amsmath,amssymb,
 aps,
floatfix,
]{revtex4-2}

\usepackage{bm}
\usepackage{graphicx}
\usepackage{hyperref}
\usepackage{color,xcolor}%
\usepackage[normalem]{ulem}

\usepackage{changes}

\begin{document}
\title{
Eccentric Extreme-Mass-Ratio Inspirals around Kazakov--Solodukhin Black Holes:
Waveform Dephasing and Parameter Degeneracies
}

\author{Shuai Qi}
\affiliation{Center for Gravitation and Cosmology, College of Physical Science and Technology, Yangzhou University, Yangzhou, 225009, China}

\author{Chang Liu}
\email[Corresponding author:]{liuchang@yzu.edu.cn}
\affiliation{Center for Gravitation and Cosmology, College of Physical Science and Technology, Yangzhou University, Yangzhou, 225009, China}

\author{Guoyang Fu}
\email[Corresponding author:]{fuguoyang@yzu.edu.cn}
\affiliation{Center for Gravitation and Cosmology, College of Physical Science and Technology, Yangzhou University, Yangzhou, 225009, China}

\author{Yu-Mei Wu}
\email[Corresponding author:]{wuyumei@yzu.edu.cn} 
\affiliation{Center for Gravitation and Cosmology, College of Physical Science and Technology, Yangzhou University, Yangzhou, 225009, China}

\begin{abstract}
Using eccentric extreme-mass-ratio inspirals (EMRIs) as high-precision probes, we investigate the imprints of the Kazakov–Solodukhin (KS) quantum-corrected black-hole spacetime on orbital dynamics and gravitational wave (GW) signals. We generate waveforms using an augmented analytic kludge (AAK) model and assess their distinguishability from Schwarzschild waveforms through a faithfulness analysis. The results show that, when the source parameters are fixed, the KS correction produces a deviation in the waveform that is distinguishable by LISA. Furthermore, the Bayesian analysis shows that the mass and orbital parameters can suppress the deviation caused by quantum gravity corrections, making it difficult to distinguish from the Schwarzschild template. 
Joint parameter inference also reveals strong degeneracies between the KS deformation and the central black-hole mass and initial orbital parameters, leaving the deformation itself poorly constrained.

\end{abstract}

\maketitle

\section{Introduction}
\label{sec:introduction}
General relativity has achieved remarkable success in describing gravitational phenomena, but the occurrence of spacetime singularities suggests that its classical description may break down in extreme regimes~\cite{Penrose1965, HawkingPenrose1970}. 
This motivates the search for a quantum theory of gravity and the exploration of quantum-gravity-inspired modifications of spacetime geometry.

Black-hole spacetimes provide a setting for exploring the possible observational consequences of such modifications. For example, the effects of quantum corrections have been investigated through black-hole shadows~\cite{Konoplya2020}, quasinormal modes~\cite{Konoplya2020,Fu2024QNMs}, and gravitational lensing~\cite{JavedHussainOvgun2022}. Gravitational waves from inspiraling compact objects can also carry information about the spacetime geometry around black holes~\cite{Ryan1995}.

Extreme-mass-ratio inspirals (EMRIs) are promising sources for future space-based gravitational-wave (GW) detectors such as the Laser Interferometer Space Antenna (LISA), TianQin, and Taiji~\cite{LISA:2017pwj,Luo2016TianQin,HuWu2017Taiji}. The detection and parameter-estimation prospects of EMRIs have been investigated for these missions~\cite{BabakGairEtAl2017,Fan2020TianQinEMRI,Zi2021TianQinNoHair,Ren2023TaijiDataChallenge}. In an EMRI system, a stellar-mass compact object gradually inspirals around a massive black hole and can complete a large number of orbital cycles over the observation period ~\cite{BabakGairEtAl2017}. 
This long-duration evolution allows the GW signal to carry rich information about the strong-field spacetime, while small corrections to the background geometry can lead to cumulative phase shifts and appreciable waveform differences~\cite{Ryan1995,CardenasAvendanoSopuerta2024}. These properties make EMRIs promising systems for testing quantum-deformed black-hole geometries and constraining their deformation parameters.

In recent years, EMRIs have been investigated for a variety of quantum-corrected black-hole spacetimes, including black-hole geometries inspired by loop quantum gravity~\cite{LiuZhang2024SelfDual,Fu2025,ZiKumar2025,Yang2025Polymerized,Chen2026}, quantum Oppenheimer--Snyder black holes~\cite{Yang2025QOS}, string-theory-corrected black holes~\cite{ZhangFuGong2025ModifiedBH}, and regular black holes~\cite{Gong2026RegularPeriodicEMRI,Zhang2026HaywardEMRI}. The observability of quantum corrections has been assessed using accumulated dephasing, waveform comparisons, and parameter-estimation forecasts.

Here we focus on the Kazakov--Solodukhin (KS) solution, a static and spherically symmetric quantum deformation of the Schwarzschild spacetime. The KS geometry was obtained by incorporating spherically symmetric quantum fluctuations of the metric and matter fields into the Schwarzschild solution, motivated by possible quantum modifications of its singular structure at short distances~\cite{KazakovSolodukhin1994}. It is characterized by a single deformation parameter and reduces to the Schwarzschild solution when this parameter vanishes, providing a simple framework for studying the effects of quantum corrections on EMRI dynamics and gravitational waveforms. The geometric, thermodynamic, perturbative, and optical properties of the KS spacetime and its extensions have been investigated in several works~\cite{KSThermodynamics1,KSThermodynamics2,Konoplya2020,JavedHussainOvgun2022,BerrySimpsonVisser2021,KSObservationalConstraints2026}.

However, different black-hole spacetimes may produce similar EMRI waveforms. 
Glampedakis and Babak showed that quasi-Kerr and Kerr waveforms can differ appreciably when the orbital parameters are held fixed, but can be brought into close agreement when those parameters are allowed to vary, giving rise to the ``confusion problem''~\cite{GlampedakisBabak2006}. Related waveform-confusion effects have been found in other non-Kerr spacetimes~\cite{Xin2019,Qiao2025KerrMOG,Gu2026SwirlingKerr}, while strong parameter degeneracies have also been identified in EMRI parameter-estimation studies~\cite{ChuaCutler2022,Zou2025Bumpy}.
Because the astrophysical source parameters are not known a priori and can partially absorb the waveform changes induced by the KS deformation, a realistic test must assess the deformation through a joint inference of the deformation and source parameters rather than through a fixed-parameter waveform comparison alone.

Motivated by these considerations, we investigate whether eccentric EMRI observations can constrain the KS deformation when the astrophysical source parameters are jointly inferred. We first compute the long-term adiabatic inspiral and compare the KS and Schwarzschild orbital phases and AAK-based waveforms~\cite{Chua2017AAK} with the source parameters fixed. The KS correction produces accumulated dephasing and waveform differences that can meet our reference LISA distinguishability criterion. We then perform a Bayesian analysis~\cite{Ashton2019Bilby,Williams2021Nessai} in which the mass and initial orbital parameters are varied jointly. We find a strong degeneracy between the KS deformation and the source parameters: variations in the mass and initial orbital parameters can largely compensate for the waveform differences induced by the KS correction. This parameter compensation makes the KS and Schwarzschild models difficult to distinguish in the setup considered here.

The remainder of this paper is organized as follows.
Section~\ref{sec:ks_geometry} introduces the KS black-hole spacetime and the dynamics of eccentric bound orbits.
Section~\ref{sec:evolution} describes the adiabatic orbital evolution under gravitational radiation reaction and the resulting phase accumulation.
Section~\ref{sec:waveform} constructs the eccentric EMRI waveforms and examines the distinguishability of the KS and Schwarzschild signals with LISA.
Section~\ref{sec:bayesian} investigates parameter compensation, Bayesian parameter inference, and the statistical distinguishability between the two models.
Finally, Section~\ref{sec:conclusion} summarizes our main results and discusses the limitations
of the present analysis.

\section{Eccentric Bound Orbits in the KS Black-Hole Spacetime}
\label{sec:ks_geometry}

\subsection{KS Black-Hole Spacetime}

Kazakov and Solodukhin investigated the deformation of the Schwarzschild spacetime induced by spherically symmetric
quantum fluctuations of the metric~\cite{KazakovSolodukhin1994}. 
In their approach, the spherically symmetric sector of four-dimensional gravity is reduced to an effective two-dimensional dilaton gravity theory, in which quantum
corrections modify the dilaton potential. In this work, we consider the resulting static and spherically symmetric KS black-hole metric
\begin{equation}
    ds^2=-f(r)dt^2+\frac{dr^2}{f(r)}
    +r^2\left(d\theta^2+\sin^2\theta\,d\phi^2\right) \, ,
\label{eq:ks_metric}
\end{equation}
where
\begin{equation}
    f(r)=\sqrt{1-\frac{a^2}{r^2}}-\frac{2M}{r} \, .
\end{equation}
Here, $r$ is the radial coordinate and $M$ denotes the black-hole mass.
The key difference between the KS and Schwarzschild spacetimes is that the curvature singularity at $r=0$ in the Schwarzschild spacetime is shifted to a finite
radius $r=a$. The parameter $a$ is a length scale characterizing the quantum correction.
In the limit $a\to0$, the KS metric reduces to the Schwarzschild solution.

In the asymptotic region, the metric function can be expanded as
\begin{equation}
    f(r)=1-\frac{2M}{r}-\frac{a^2}{2r^2}
    -\frac{a^4}{8r^4}
    +\mathcal{O}\left(\frac{a^6}{r^6}\right) \, .
\label{eq:ks_large_r}
\end{equation}
The leading deviation from the Schwarzschild metric therefore appears at order $a^2/r^2$.

\subsection{Eccentric Bound Geodesics}
In the extreme-mass-ratio limit, and neglecting radiation reaction, the secondary compact object can be treated as a test particle moving along timelike geodesics of the KS spacetime. For convenience, we restrict the motion to the equatorial plane $\theta=\pi/2$. The Lagrangian per unit mass of the test particle is then given by
\begin{equation}
    2\mathcal{L} = -f(r)\dot t^{\,2} +\frac{\dot r^{\,2}}{f(r)}+r^2\dot\phi^{\,2} \, ,
\label{eq:geodesic_lagrangian}
\end{equation}
where the overdot denotes differentiation with respect to the proper time $\tau$.

Stationarity and spherical symmetry give two conserved quantities, the energy $E$ and angular momentum $L$ per unit mass of the test particle,
\begin{equation}
    E=f(r)\dot t,
\qquad
    L=r^2\dot\phi  \, .
\label{eq:EL}
\end{equation}
Together with the normalization of the four-velocity, $g_{\mu\nu}u^\mu u^\nu=-1$, these relations give the radial equation
\begin{equation}
    \dot r^{\,2} = E^2-f(r)\left(1+\frac{L^2}{r^2}\right) \, .
\label{eq:radial_motion}
\end{equation}
Following the standard parametrization of eccentric bound orbits~\cite{CutlerKennefickPoisson1994, Fu2025, Chen2026}, we introduce the semi-latus rectum $p$, eccentricity $e$, and true anomaly parameter $\chi$,
\begin{equation}
    r(\chi) =\frac{Mp}{1+e\cos\chi} \, ,
\qquad
    r_{\rm p}=\frac{Mp}{1+e} \, ,
\qquad
    r_{\rm a}=\frac{Mp}{1-e} \, ,
\label{eq:eccentric_parameterization}
\end{equation}
where $r_{\rm p}$ and $r_{\rm a}$ are the periapsis and apoapsis radii, respectively. We also introduce the dimensionless KS deformation parameter $\hat a=a/M$.

At the two radial turning points, $\dot r=0$, Eq.~\eqref{eq:radial_motion}  gives
\begin{equation}
    E^2=f(r_{\rm p})\left(1+\frac{L^2}{r_{\rm p}^2}\right)=f(r_{\rm a})\left(1+\frac{L^2}{r_{\rm a}^2}\right) \, .
\label{eq:turning_conditions}
\end{equation}
Solving the turning-point equations at $r_{\rm p}$ and $r_{\rm a}$ for $E^2$ and $L^2$ gives
\begin{equation}
\begin{aligned}
    E^2(p,e,\hat a)&=\frac{(r_{\rm a}^2-r_{\rm p}^2)f(r_{\rm a})f(r_{\rm p})}{r_{\rm a}^2f(r_{\rm p})-r_{\rm p}^2f(r_{\rm a})}  \, ,
\\
    L^2(p,e,\hat a)&=\frac{r_{\rm p}^2r_{\rm a}^2\left[f(r_{\rm a})-f(r_{\rm p})\right]}{r_{\rm a}^2f(r_{\rm p})-r_{\rm p}^2f(r_{\rm a})} \, .
\end{aligned}
\label{eq:EL_pe}
\end{equation}

For a given KS deformation $\hat a$ and orbital parameters $(p,e)$, Eq.~\eqref{eq:EL_pe} determines the conserved energy and angular momentum of the corresponding bound geodesic.
In the Schwarzschild limit $\hat a\rightarrow0$, these expressions reduce to the standard results for eccentric Schwarzschild orbits.

\subsection{Fundamental Orbital Frequencies}
\label{subsec:fundamental_frequencies}
For eccentric equatorial orbits, the radial and azimuthal motions are characterized by two fundamental frequencies, $\Omega_r$ and $\Omega_\phi$, respectively.
These frequencies determine the radial and azimuthal phase evolution and will later enter the EMRI waveform.
Using the radial parametrization $r=r(\chi)$ in Eq.~\eqref{eq:eccentric_parameterization}, together with Eqs.~\eqref{eq:EL} and \eqref{eq:radial_motion}, we obtain
\begin{equation}
\begin{aligned}
    \frac{dt}{d\chi}&=\frac{E}{f(r)}\frac{|dr/d\chi|}{\sqrt{E^2-f(r)\left(1+L^2/r^2\right)}} \, ,
\\
    \frac{d\phi}{d\chi}&=\frac{L}{r^2}\frac{|dr/d\chi|}{\sqrt{E^2-f(r)\left(1+L^2/r^2\right)}}  \, .
\end{aligned}
\label{eq:orbit_integrands}
\end{equation}

The radial period $T_r$ and the azimuthal angle accumulated over one radial cycle are
\begin{equation}
    T_r=2\int_0^\pi\frac{dt}{d\chi}\,d\chi \, ,
\qquad
    \Delta\phi=2\int_0^\pi\frac{d\phi}{d\chi}\,d\chi \,  .
\label{eq:period_integrals}
\end{equation}
The corresponding fundamental frequencies are then defined by
\begin{equation}
    \Omega_r=\frac{2\pi}{T_r} \, ,
\qquad
    \Omega_\phi=\frac{\Delta\phi}{T_r} \, .
\label{eq:fundamental_frequencies}
\end{equation}
Here $\Omega_r$ is the frequency of the radial oscillation and $\Omega_\phi$ gives the average azimuthal frequency over one radial period.
The difference between the two frequencies gives rise to relativistic periapsis precession.

To compute the orbital frequencies, we first expand $dt/d\chi$ and $d\phi/d\chi$ at large $p$, and then perform the integrals in Eq.~\eqref{eq:period_integrals} to obtain $T_r$ and $\Delta\phi$. The frequencies follow from Eq.~\eqref{eq:fundamental_frequencies}. The resulting large-$p$ expansions of $\Omega_r$ and $\Omega_\phi$ are
\begin{equation}
\begin{aligned}
M\Omega_\phi
&=\frac{X^{3/2}}{p^{3/2}}
\left[1+\frac{3e^2+\hat a^2/4}{p}\right]
+\mathcal{O}(p^{-7/2}),
\\[6pt]
M\Omega_r
&=\frac{X^{3/2}}{p^{3/2}}
\left[1-\frac{3X}{p}
+\frac{3X}{4p^2}
\left(12X-8-10\sqrt{X}
-\hat a^2(2+\sqrt{X})\right)\right]
+\mathcal{O}(p^{-9/2}).
\end{aligned}
\label{eq:omega_large_p}
\end{equation}
where $X=1-e^2$ is introduced for notational convenience.

In the Schwarzschild limit $\hat a\rightarrow0$, these expressions reduce to the Schwarzschild frequencies.
The leading KS correction enters $\Omega_\phi$ at order $p^{-5/2}$ and $\Omega_r$ at order $p^{-7/2}$.
Thus, the KS deformation modifies the radial and azimuthal motions at different orders in the weak-field expansion. For the numerical results below, we use large-$p$ expansions of $T_r$ and $\Delta\phi$ through
relative order $p^{-5}$.

\section{Adiabatic Orbital Evolution and Phase Accumulation}
\label{sec:evolution}
For an EMRI system, the radiation-reaction timescale is much longer than the orbital period.
We therefore adopt the adiabatic approximation, in which the orbital parameters are assumed to vary negligibly over a single orbital period, so that the inspiral can be described as a sequence of slowly evolving bound geodesics~\cite{Hughes2005, Isoyama2022}.
The evolution from one geodesic to the next is driven by the orbit-averaged energy and angular momentum carried away by gravitational radiation.

Here, the orbital motion is determined by relativistic geodesics in the KS spacetime, while the radiation reaction is modeled with the leading-order quadrupole formula.
Within this semirelativistic treatment, we compute the secular evolution of the eccentric orbit and the corresponding long-term phase accumulation.

\subsection{Orbit-Averaged Quadrupole Radiation Fluxes}
\label{subsec:flux}
We denote the mass of the central black hole by $M$ and the mass of the secondary compact object by $\mu$, and define the mass ratio
\[
q=\frac{\mu}{M}\ll1 .
\]
We introduce the dimensionless radial and time coordinates $x=r/M,\quad T=t/M$.
From this point onward, we normalize the angular momentum by $M$ and continue to denote $L/M$ by $L$.
At each stage of the adiabatic inspiral, the quantities $E(p,e,\hat a)$ and $L(p,e,\hat a)$ derived in Sec.~\ref{sec:ks_geometry} specify the instantaneous KS bound geodesic.

To compute the leading gravitational radiation, we map the equatorial geodesic onto the dimensionless Cartesian trajectory $\bm{x}(T)=(x(T)\cos\phi(T),x(T)\sin\phi(T),0)$.
The physical trace-free mass quadrupole moment is written as $I_{ij}=\mu M^2 Q_{ij}$. 
The dimensionless quadrupole moment is defined as~\cite{Thorne1980,PetersMathews1963,Peters1964}
\begin{equation}
    Q_{ij}=x_i x_j-\frac{1}{3}\delta_{ij}x^2  \, .
\label{eq:quadrupole_moment}
\end{equation}

Because the orbital parameters vary only slowly over one radial period, the radiation fluxes can be averaged along each instantaneous bound geodesic.
Denoting the dimensionless radial period by $\mathcal{T}_r=T_r/M$, the coordinate-time average of an orbital quantity $Y$ is defined as
\begin{equation}
    \langle Y\rangle_T=\frac{1}{\mathcal{T}_r}\int_0^{2\pi}Y(\chi)\frac{dT}{d\chi}d\chi  \, .
\label{eq:time_average}
\end{equation}

We define $\mathcal F_E$ and $\mathcal F_L$ as the dimensionless, orbit-averaged energy and angular momentum fluxes.
The overall factor of the mass ratio $q$ is omitted here and will enter the orbital-evolution equations below.
Within the quadrupole approximation, they are given by~\cite{Thorne1980,PetersMathews1963,Peters1964}
\begin{equation}
    \mathcal F_E=\frac{1}{5}\left\langle\frac{d^3Q_{ij}}{dT^3}\frac{d^3Q_{ij}}{dT^3}\right\rangle_T  \, ,
\label{eq:quad_energy_flux}
\end{equation}
\begin{equation}
    \mathcal F_L=\frac{2}{5}\epsilon_{3ij}\left\langle\frac{d^2Q_{ik}}{dT^2}\frac{d^3Q_{jk}}{dT^3}\right\rangle_T  \, .
\label{eq:quad_angular_flux}
\end{equation}
Here, $\epsilon_{ijk}$ denotes the three-dimensional Levi-Civita symbol, with $\epsilon_{123}=+1$, and the index $3$ corresponds to the direction perpendicular to the equatorial orbital plane.

The large-$p$ expansions of the energy and angular momentum fluxes are given by
\begin{align}
    \mathcal{F}_E(p,e,\hat a)={}&\frac{X^{3/2}}{15}\frac{96+292e^2+37e^4}{p^5}
\label{eq:KS_energy_flux}
\\
    &+\frac{X^{3/2}}{15}\frac{159e^6+1350e^4+528e^2+\hat a^2(198e^4+624e^2+144)}{p^6}+\mathcal{O}(p^{-7}) \, ,
\notag
\\
    \mathcal{F}_L(p,e,\hat a)={}&\frac{X^{3/2}}{5}\left[\frac{32+28e^2}{p^{7/2}}+\frac{108e^4+152e^2+\hat a^2(2e^4+63e^2+40)}{p^{9/2}}+\mathcal{O}(p^{-11/2})\right] \, .
\label{eq:KS_angular_flux}
\end{align}

The subleading terms in Eqs.~\eqref{eq:KS_energy_flux} and \eqref{eq:KS_angular_flux} arise from the large-$p$ expansion of the KS geodesic motion within the same quadrupole prescription.
Within this approximation, the KS deformation does not modify the quadrupole radiation. 
Instead, it enters the orbit-averaged fluxes through the modified orbital motion.
The leading KS contribution is proportional to $\hat a^2$ and appears one order beyond the leading flux in both $\mathcal F_E$ and $\mathcal F_L$.
These flux corrections, together with the KS-modified relations $E(p,e,\hat a)$ and $L(p,e,\hat a)$, determine the long-term inspiral evolution discussed below.

\subsection{Adiabatic Orbital Evolution Equations}
\label{subsec:adiabatic_evolution}
The orbit-averaged fluxes $\mathcal F_E$ and $\mathcal F_L$ drive the evolution of the bound orbit.
With the dimensionless time $T$, the balance equations are
~\cite{Peters1964,Fu2025,Chen2026}
\begin{equation}
\frac{dE}{dT}
=
-q\mathcal F_E,
\qquad
\frac{dL}{dT}
=
-q\mathcal F_L  \, .
\label{eq:balance_equation}
\end{equation}
The minus signs account for the loss of orbital energy and angular momentum through gravitational radiation and the small mass ratio $q\ll1$ sets the radiation-reaction timescale.

As shown in Eq.~\eqref{eq:EL_pe}, for a fixed spacetime parameter $\hat a$, the geodesic energy and angular momentum depend on the orbital parameters $p$ and $e$. Applying the chain rule, we can rewrite the balance equations as
\begin{align}
\frac{\partial E}{\partial p}\frac{dp}{dT}
+
\frac{\partial E}{\partial e}\frac{de}{dT}
&=
-q\mathcal F_E,
\label{eq:pevolution_energy}
\\
\frac{\partial L}{\partial p}\frac{dp}{dT}
+
\frac{\partial L}{\partial e}\frac{de}{dT}
&=
-q\mathcal F_L  \, .
\label{eq:pevolution}
\end{align}
These two coupled equations are solved for $dp/dT$ and $de/dT$ at each stage of the inspiral, thereby determining the adiabatic evolution of $p(T)$ and $e(T)$.

The KS deformation enters the inspiral in two ways.
It modifies the relation between $(E,L)$ and $(p,e)$ through the KS geodesic dynamics, and it also modifies the orbit-averaged radiation fluxes through the deformed orbital motion.
Both effects are included in Eqs.~\eqref{eq:pevolution_energy} and~\eqref{eq:pevolution}.

We now numerically solve the evolution equations for $p(T)$ and $e(T)$ for an eccentric EMRI system with $M=10^6M_\odot,\mu=10M_\odot,q\simeq10^{-5},p_0=10$.
We consider two initial eccentricities, $e_0=0.01$ and $e_0=0.1$. We adopt an observation time of one sidereal year, $T_{\rm obs}=365.256~\mathrm{days}$.
Since the KS metric depends on $a^2$, we take $\hat a\geq0$ and set $\hat a=0.001,\;0.01,\;0.1,\;0.4$ to illustrate the dependence of the orbital evolution on the deformation strength.

\begin{figure}[htbp]
    \centering
    \includegraphics[width=0.98\linewidth]{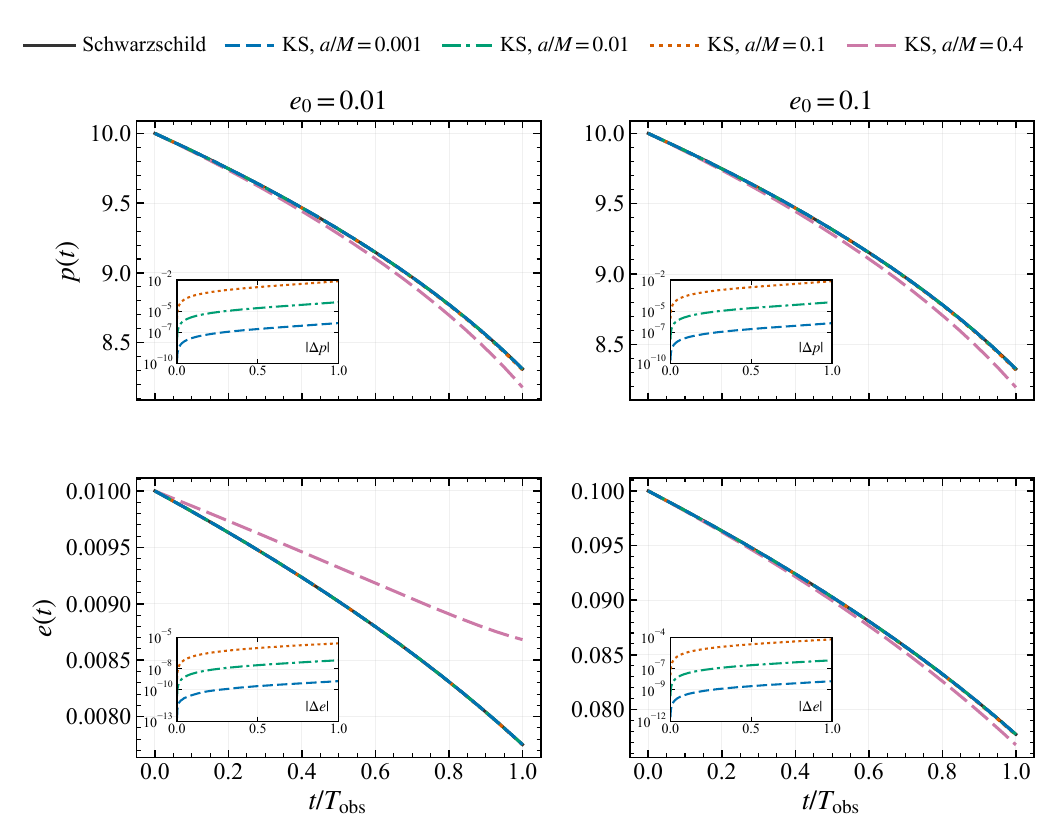}
    \caption{
    Orbital evolution of eccentric EMRIs in the KS and Schwarzschild spacetimes.
    The upper and lower rows show $p(t)$ and $e(t)$, respectively, while the left and right columns correspond to $e_0=0.01$ and $e_0=0.1$.
    The insets show the absolute differences $|\Delta p|=|p_{\rm KS}-p_{\rm Schw}|$ and $|\Delta e|=|e_{\rm KS}-e_{\rm Schw}|$ on a logarithmic vertical scale for $\hat a=0.001,\,0.01,$ and $0.1$.
    }
    \label{fig:orbital_evolution}
\end{figure}

Figure~\ref{fig:orbital_evolution} compares the orbital evolution in the KS and Schwarzschild spacetimes.
The evolution equations are integrated in the dimensionless time $T$, while physical time is used in the figure.
For both initial eccentricities, the semilatus rectum and eccentricity decrease throughout the inspiral. 
For weak KS deformations, the evolution remains close to the Schwarzschild case, whereas larger values of $\hat a$ produce increasingly visible differences in both $p(t)$ and $e(t)$.
For $e_0=0.1$, a larger KS deformation leads to a slightly smaller final eccentricity than in Schwarzschild.
For $e_0=0.01$, the $\hat a=0.4$ case instead retains a somewhat larger eccentricity at late times.
The insets show
$|\Delta p|=|p_{\rm KS}-p_{\rm Schw}|$
and
$|\Delta e|=|e_{\rm KS}-e_{\rm Schw}|$ to make the small departures from the Schwarzschild evolution more visible.

\subsection{Accumulated Phase Evolution}
\label{subsec:phase_evolution}
As the orbital parameters $p(T)$ and $e(T)$ evolve, the radial and azimuthal frequencies also change with time.
The corresponding accumulated phases are
\begin{equation}
\Phi_A(T)
=
\int_0^T
M\Omega_A[p(T'),e(T'),\hat a]\,dT',
\qquad
A=r,\phi \, ,
\label{eq:phase_evolution}
\end{equation}
here we set $\Phi_A(0)=0$.
We define the phase difference between the KS and Schwarzschild cases as
\begin{equation}
\Delta\Phi_A(T)
=
\Phi_A^{\rm KS}(T)
-
\Phi_A^{\rm Schw}(T),
\qquad
A=r,\phi  \, .
\label{eq:phase_difference}
\end{equation}
Because both the orbital frequencies and the inspiral trajectory are modified by the KS deformation, $\Delta\Phi_A$ contains the effect of these two parts.

\begin{figure}[htbp]
    \centering
    \includegraphics[width=0.98\linewidth]{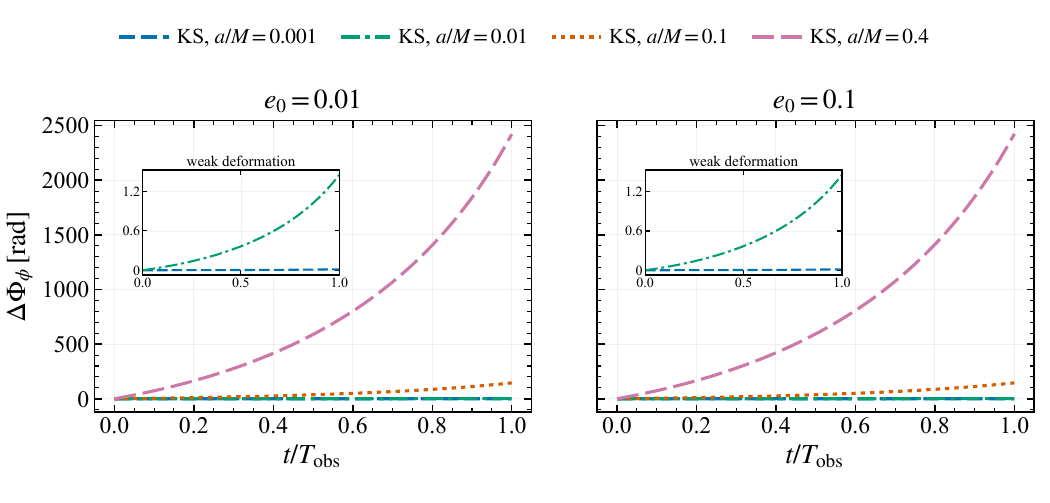}
    \caption{
    Accumulated azimuthal phase difference
    $\Delta\Phi_\phi=\Phi_\phi^{\rm KS}-\Phi_\phi^{\rm Schw}$
    for different values of the KS deformation parameter $\hat a=a/M$.
    The left and right panels correspond to $e_0=0.01$
    and $e_0=0.1$, respectively.
    The insets show enlarged views for small values of $\hat a$.
    }
    \label{fig:azimuthal_dephasing}
\end{figure}

Figure~\ref{fig:azimuthal_dephasing} shows the accumulated azimuthal dephasing $\Delta\Phi_\phi$.
For both initial eccentricities, the phase difference grows throughout the inspiral and increases rapidly with the KS deformation.

For the one-year observation considered here, the final values of $\Delta\Phi_\phi$ for $\hat a=0.001,0.01,0.1,$ and $0.4$ are approximately $1.45\times10^{-2},1.45,1.46\times10^2,$ and $2.42\times10^3~{\rm rad}$, respectively, for $e_0=0.01$; the corresponding results for $e_0=0.1$ are very similar.
In the weak-deformation regime, increasing $\hat a$ from $0.001$ to $0.01$ increases the accumulated dephasing by approximately two orders of magnitude, consistent with the leading $\hat a^2$ dependence derived above.
Thus, even relatively small frequency corrections can accumulate into appreciable orbital dephasing over a long EMRI evolution.

To identify the origin of this accumulated dephasing, we separate the instantaneous frequency difference into two contributions.
First, at the same Schwarzschild orbital state, the KS geometry directly changes the fundamental frequencies.
Second, the KS correction changes the inspiral trajectory itself, so that the KS and Schwarzschild systems are subsequently evaluated at different values of $p(T)$ and $e(T)$.
For clarity, we denote the fundamental frequencies in the KS and Schwarzschild spacetimes by
\[
\Omega_A^{\rm KS}(p,e)
\equiv
\Omega_A(p,e,\hat a),
\qquad
\Omega_A^{\rm Schw}(p,e)
\equiv
\Omega_A(p,e,0),
\qquad A=r,\phi .
\]
Using this notation, we define
\begin{align}
\delta\Omega_A^{\rm freq}(T)
={}&
\Omega_A^{\rm KS}
\!\left[p^{\rm Schw}(T),e^{\rm Schw}(T)\right]
-
\Omega_A^{\rm Schw}
\!\left[p^{\rm Schw}(T),e^{\rm Schw}(T)\right] \, ,
\nonumber\\
\delta\Omega_A^{\rm traj}(T)
={}&
\Omega_A^{\rm KS}
\!\left[p^{\rm KS}(T),e^{\rm KS}(T)\right]
-
\Omega_A^{\rm KS}
\!\left[p^{\rm Schw}(T),e^{\rm Schw}(T)\right],
\qquad
A=r,\phi  \, .
\label{eq:frequency_decomposition}
\end{align}
The first term isolates the direct frequency shift produced by the KS geometry at fixed orbital parameters, while the second measures the additional shift produced by the difference between the KS and Schwarzschild inspiral trajectories.

The corresponding accumulated contributions are
\begin{equation}
\Delta\Phi_A^{\rm freq}(T)
=
\int_0^T
M\delta\Omega_A^{\rm freq}(T')\,dT' \, ,
\qquad
\Delta\Phi_A^{\rm traj}(T)
=
\int_0^T
M\delta\Omega_A^{\rm traj}(T')\,dT' \, ,
\label{eq:phase_decomposition}
\end{equation}
so that, by construction, $\Delta\Phi_A=\Delta\Phi_A^{\rm freq}+\Delta\Phi_A^{\rm traj}$.
The trajectory contribution should not be interpreted as a purely dissipative correction.
The separation between the two inspiral trajectories is determined by both the KS geodesic dynamics and the modified orbit-averaged fluxes through the evolution equations in Sec.~\ref{subsec:adiabatic_evolution}.

\begin{figure}[htbp]
    \centering
    \includegraphics[width=0.90\linewidth]{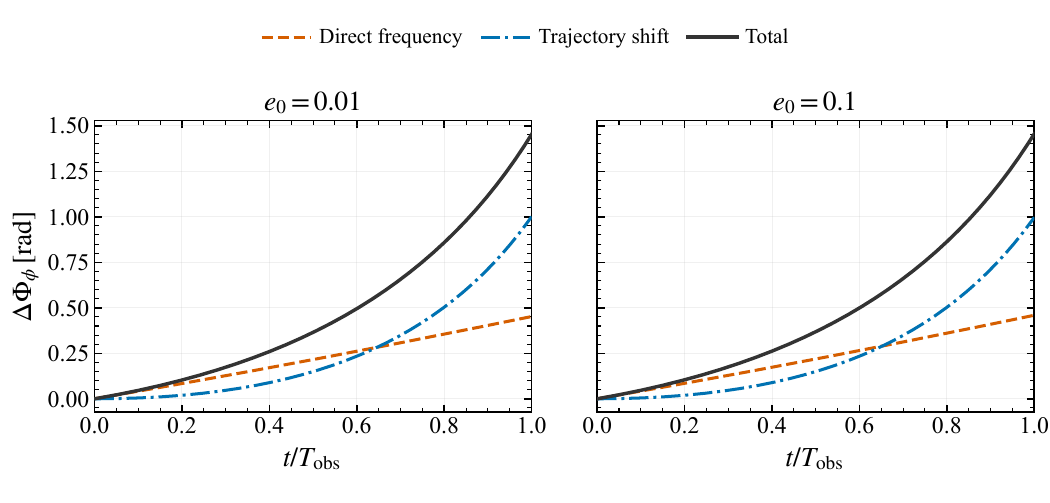}
    \caption{
    Decomposition of the accumulated azimuthal dephasing for $\hat a=0.01$.
    The left and right panels correspond to $e_0=0.01$ and $e_0=0.1$, respectively.
    The dashed and dash-dotted curves show the direct-frequency and trajectory contributions, $\Delta\Phi_\phi^{\rm freq}$ and $\Delta\Phi_\phi^{\rm traj}$, while the solid curve shows their sum
    $\Delta\Phi_\phi$.
    }
    \label{fig:dephasing_decomposition}
\end{figure}

Figure~\ref{fig:dephasing_decomposition} shows this decomposition for $\hat a=0.01$.
For both $e_0=0.01$ and $e_0=0.1$, the direct frequency contribution is larger at early times.
As the inspiral proceeds, the trajectory contribution grows and eventually becomes the larger contribution to the total azimuthal dephasing.

At the end of the one-year evolution, for $e_0=0.01$ we obtain
\[
\Delta\Phi_\phi^{\rm freq}\simeq0.452~{\rm rad},
\qquad
\Delta\Phi_\phi^{\rm traj}\simeq1.001~{\rm rad},
\qquad
\Delta\Phi_\phi\simeq1.453~{\rm rad}.
\]
For $e_0=0.1$, the corresponding values are
\[
\Delta\Phi_\phi^{\rm freq}\simeq0.459~{\rm rad},
\qquad
\Delta\Phi_\phi^{\rm traj}\simeq0.997~{\rm rad},
\qquad
\Delta\Phi_\phi\simeq1.456~{\rm rad}.
\]
Thus, the trajectory shift accounts for approximately $69\%$ of the final azimuthal dephasing, while the direct frequency shift accounts for approximately $31\%$. The two contributions have the same sign and reinforce each other.

This decomposition shows that the long-term KS dephasing cannot be understood solely from the instantaneous frequency shift at fixed orbital parameters.
Radiation reaction continuously moves the system through a sequence of bound geodesics, and the small differences between the KS and Schwarzschild trajectories accumulate together with the direct frequency correction.
The resulting orbital dephasing is mapped into the GW signal in the next section.

\section{Eccentric GWs and LISA Distinguishability}
\label{sec:waveform}
In this section, using the orbital evolution and accumulated phases obtained in Sec.~\ref{sec:evolution}, we first construct the corresponding eccentric EMRI waveforms and include the time-dependent LISA response.
We then compare the KS and Schwarzschild signals using the noise-weighted faithfulness.

\subsection{Eccentric EMRI GW Waveforms}
\label{subsec:eccentric_waveform}
We construct the eccentric EMRI waveform using the harmonic quadrupole prescription adopted in the AAK framework~\cite{BarackCutler2004,Chua2017AAK,Fu2025,Chen2026}.
The time-dependent orbital quantities $p(t)$, $e(t)$, $\Phi_r(t)$, and $\Phi_\phi(t)$ obtained in the previous section are used directly in the waveform generation.

The amplitude of the waveform is given by~\cite{Fu2025}
\begin{equation}
\mathcal A(t)
=
\left[M\Omega_\phi(t)\right]^{2/3}
\frac{\mu}{D_L} \, ,
\label{eq:waveform_amplitude}
\end{equation}
where $D_L$ is the luminosity distance.

For an eccentric orbit, the difference between the azimuthal and radial phases describes the accumulated periapsis precession. 
We therefore define
\begin{equation}
\gamma
=
\Phi_\phi-\Phi_r  \, .
\end{equation}
Let $(\theta_S,\phi_S)$ specify the source direction and $(\theta_L,\phi_L)$ the direction of the orbital angular momentum.
The inclination angle $\iota$ between the orbital angular momentum and the line of sight is then given by
\begin{equation}
\cos\iota
=
\cos\theta_L\cos\theta_S
+
\sin\theta_L\sin\theta_S
\cos(\phi_L-\phi_S) \, .
\label{eq:gamma_inclination}
\end{equation}

The radiation from an eccentric orbit is written as a sum over harmonics~\cite{BarackCutler2004,Fu2025}.
For the source waveform, the phase of the $n$-th radial harmonic is $\Psi_n=n\Phi_r$.
We denote by $J_k$ the Bessel function of the first kind and use the shorthand notation $J_k\equiv J_k(ne)$.
The harmonic coefficients are
\begin{equation}
\begin{aligned}
a_n
={}&
-n
\left[
J_{n-2}
-2eJ_{n-1}
+\frac{2}{n}J_n
+2eJ_{n+1}
-J_{n+2}
\right]
\cos\Psi_n ,
\\
b_n
={}&
-n\sqrt{1-e^2}
\left[
J_{n-2}
-2J_n
+J_{n+2}
\right]
\sin\Psi_n ,
\\
c_n
={}&
2J_n\cos\Psi_n .
\end{aligned}
\label{eq:harmonic_coefficients}
\end{equation}
Summing over the first $N_h$ harmonics, we define
\begin{equation}
A_h
=
\sum_{n=1}^{N_h}a_n,
\qquad
B_h
=
\sum_{n=1}^{N_h}b_n,
\qquad
C_h
=
\sum_{n=1}^{N_h}c_n .
\label{eq:harmonic_sums}
\end{equation}
The two GW polarizations are then
\begin{equation}
\begin{aligned}
h_+
={}&
\mathcal A
\Big[
-(1+\cos^2\iota)
\left(
A_h\cos2\gamma
-
B_h\sin2\gamma
\right)
+
(1-\cos^2\iota)C_h
\Big],
\\
h_\times
={}&
2\mathcal A\cos\iota
\left(
B_h\cos2\gamma
+
A_h\sin2\gamma
\right).
\end{aligned}
\label{eq:waveform_polarizations}
\end{equation}

Within this waveform prescription, the KS deformation enters through the orbital frequencies and inspiral evolution rather than through a modification of the quadrupole radiation formula.
The evolution of $p(t)$ and $e(t)$ changes the harmonic amplitudes, while the accumulated phases $\Phi_r(t)$ and $\Phi_\phi(t)$ enter the harmonic phase and the periapsis-precession phase.
The orbital dephasing found in Sec.~\ref{subsec:phase_evolution} therefore produces a corresponding dephasing in the gravitational waveform.

For the low eccentricities considered here, $e_0=0.01$ and $e_0=0.1$, the waveform is dominated by the leading harmonics. 
We therefore retain the first four harmonics, $N_h=4$, throughout each inspiral. 

\subsection{LISA Response}
\label{subsec:lisa_response}
The three-arm LISA detector can be represented by two effective
Michelson responses, labeled I and II~\cite{BarackCutler2004}.
Their GW strains follow the harmonic decomposition of the
polarizations defined above:
\begin{equation}
h_{\rm I,II}(t)=\frac{\sqrt{3}}{2}
\left[F^{+}_{\rm I,II}(t)h_+(t)
+F^{\times}_{\rm I,II}(t)h_\times(t)\right].
\label{eq:lisa_channels}
\end{equation}
Here $F^{+,\times}_{\rm I,II}(t)$ are the antenna-pattern functions.
In the numerical analysis below, we adopt a single-response setup and use $h_{\rm I}$ for the waveform comparison, faithfulness, and subsequent parameter analyses.

Unless otherwise stated, we set $M=10^6M_\odot$, $\mu=10M_\odot$, $p_0=10$, and $D_L=1\,{\rm Gpc}$. We choose $(\theta_S,\phi_S)=(\pi/3,\pi/2)$ and $(\theta_L,\phi_L)=(\pi/4,\pi/4)$, with $\Phi_r(0)=\Phi_\phi(0)=0$. The figure-specific values of $e_0$ and $\hat a$ are given in the corresponding captions.

\begin{figure}[htbp]
    \centering
    \includegraphics[width=\linewidth]
    {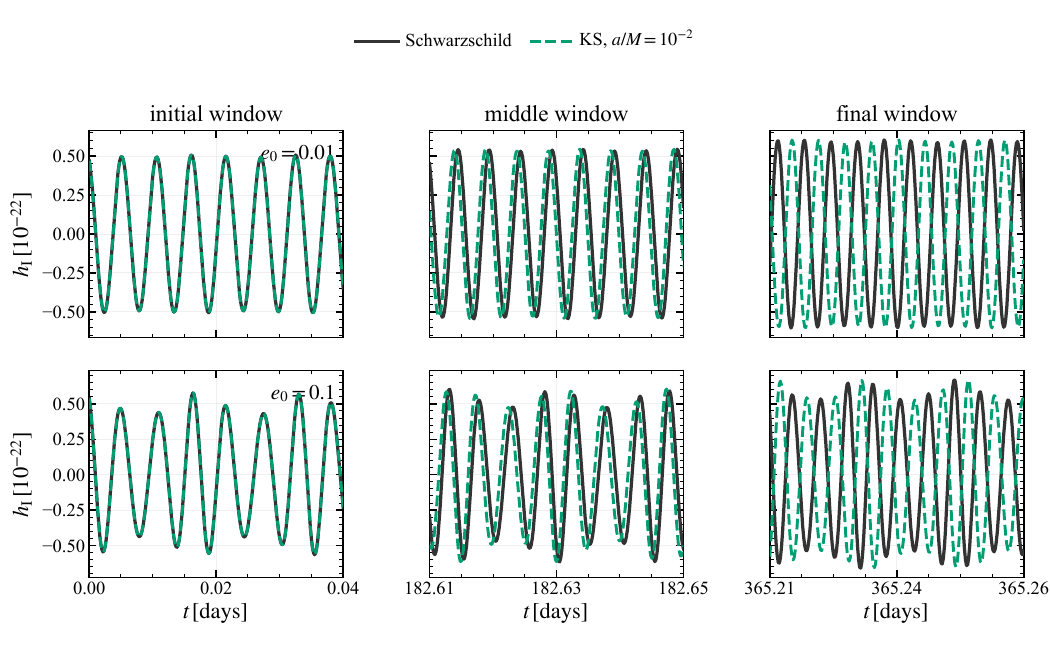}
    \caption{
    Comparison of the LISA response $h_{\rm I}(t)$ for eccentric EMRIs in the Schwarzschild and KS spacetimes.
    The upper and lower rows correspond to $e_0=0.01$ and $e_0=0.1$, respectively.
    The left, middle, and right columns show short time intervals near the beginning, middle, and end of the observation.
    The initial semilatus rectum is $p_0=10$, and the KS deformation is fixed at $\hat a=0.01$.
    }
    \label{fig:waveform_comparison}
\end{figure}
Figure~\ref{fig:waveform_comparison} compares $h_{\rm I}(t)$ in the KS and Schwarzschild cases. For both initial eccentricities, the two signals nearly overlap at early times. A visible phase difference develops as the inspiral proceeds and becomes larger near the end of the observation. This is consistent with the accumulated orbital dephasing shown in Fig.~\ref{fig:azimuthal_dephasing}.

\subsection{Faithfulness and LISA Distinguishability}
\label{subsec:faithfulness}
To quantify the difference between the Schwarzschild and KS signals, we calculate the faithfulness of their $h_{\rm I}$ waveforms using a noise-weighted cross-correlation~\cite{Fu2025,Katz2021FEW}. We define
\begin{equation}
\mathcal F
=
\frac{\left|\langle h_{\rm I}^{\rm Schw},
h_{\rm I}^{\rm KS}\rangle_{\!c}\right|}
{\sqrt{
\langle h_{\rm I}^{\rm Schw},h_{\rm I}^{\rm Schw}\rangle_{\!c}
\langle h_{\rm I}^{\rm KS},h_{\rm I}^{\rm KS}\rangle_{\!c}
}},
\qquad
\langle a,b\rangle_{\!c}
=
4\int_{f_{\min}}^{f_{\max}}
\frac{\tilde a^{*}(f)\tilde b(f)}{S_n(f)}\,df .
\label{eq:faithfulness}
\end{equation}
Here $S_n(f)$ is the one-sided LISA strain-noise power spectral density~\cite{RobsonCornishLiu2019}.

In the limit of a high signal-to-noise ratio (SNR) $\rho$, a commonly used reference mismatch for a $D$-dimensional waveform-parameter space is~\cite{LindblomOwenBrown2008, Chen2026}
\begin{equation}
1-\mathcal F_{\rm thr}
\simeq
\frac{D}{2\rho^2}.
\label{eq:faithfulness_threshold}
\end{equation}
For comparison with previous EMRI analyses, we adopt the benchmark values $D=7$ and $\rho=30$, yielding $\mathcal F_{\rm thr}\simeq0.9961$. We use this value only as a reference criterion for fixed-parameter waveform distinguishability~\cite{Chen2026}.

\begin{figure}[htbp]
    \centering
    \includegraphics[width=0.82\linewidth]
    {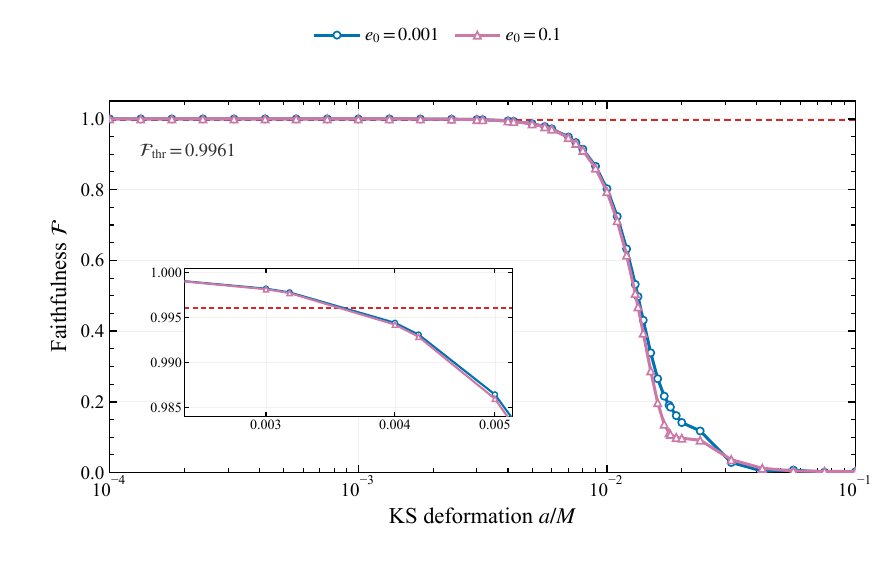}
    \caption{
    Faithfulness between the Schwarzschild and KS $h_{\rm I}$ signals 
    over one sidereal year as a function of $\hat a=a/M$, with the
    source parameters held fixed.
    Blue circles and magenta triangles correspond to $e_0=0.001$
    and $e_0=0.1$, respectively.
    The dashed line marks the reference threshold
    $\mathcal F_{\rm thr}=0.9961$; the inset enlarges the crossing region.
    }
    \label{fig:faithfulness}
\end{figure}

Figure~\ref{fig:faithfulness} shows the one-year faithfulness between the KS and Schwarzschild signals as a function of the deformation parameter $\hat a=a/M$.
For small $\hat a$, the two signals remain very similar and $\mathcal F$ stays close to unity.
As $\hat a$ increases, the accumulated orbital dephasing generally reduces the similarity between the two signals.
For both $e_0=0.001$ and $e_0=0.1$, the faithfulness falls below the reference threshold near $\hat a\simeq3.6\times10^{-3}$.
Thus, within the fixed-parameter comparison adopted here, the difference between the KS and Schwarzschild signals can reach the reference distinguishability level after one year of evolution.

\section{Parameter Degeneracies and Bayesian Inference}
\label{sec:bayesian}
The faithfulness analysis in Sec.~\ref{subsec:faithfulness} compares the KS and Schwarzschild signals while keeping the source parameters fixed.
A low faithfulness therefore shows that the KS deformation can produce an appreciable signal difference, but it does not establish that this difference can still be distinguished once the source parameters are allowed to vary.
To investigate this question, we use a KS signal with
\begin{equation}
\epsilon_{\rm KS}\equiv\hat a^{\,2}=10^{-4},
\qquad
M=10^6M_\odot,
\qquad
\mu=10M_\odot,
\qquad
p_0=10,
\qquad
e_0=0.1
\label{eq:ks_reference_injection}
\end{equation}
as the reference injection.
We first investigate whether changes in the mass and initial orbital parameters of a Schwarzschild waveform can compensate for the KS-induced waveform difference.
We then perform Bayesian parameter estimation within the KS model and, finally, compare the Bayesian evidences of the KS and Schwarzschild models.

\subsection{Waveform Compensation by Source Parameters}
\label{subsec:parameter_compensation}
Using the KS signal as the injection, we compare it with two Schwarzschild waveforms.
The first one has the same values of $(M,\mu,p_0,e_0)$ as the KS injection.
For the second one, the four parameters are varied to maximize the Gaussian likelihood defined below.
We refer to the resulting template as the best-fit Schwarzschild template.

\begin{figure}[htbp]
    \centering
    \includegraphics[width=0.85\linewidth]
    {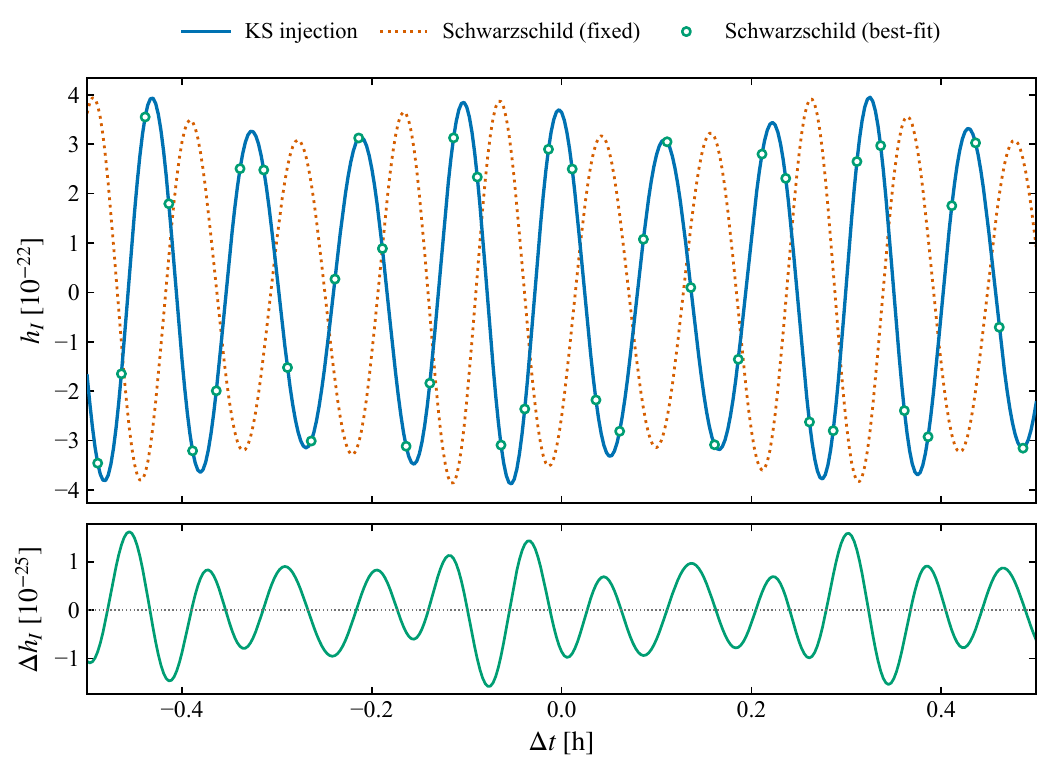}
    \caption{
    Compensation of the KS waveform by adjusting the source parameters of a Schwarzschild template over a one-year observation.
    The upper panel shows a short late-time interval of the KS injection, the Schwarzschild waveform with the same source parameters, and the best-fit Schwarzschild waveform obtained by varying $(M,\mu,p_0,e_0)$.
    The lower panel shows the residual between the KS injection and the best-fit Schwarzschild waveform.
    }
    \label{fig:waveform_parameter_compensation}
\end{figure}

Figure~\ref{fig:waveform_parameter_compensation} illustrates this waveform compensation in the time domain.
The fixed-parameter Schwarzschild template is visibly dephased from the KS injection, whereas the best-fit Schwarzschild template nearly overlaps the injected signal.
The lower panel shows the residual between the KS injection and the best-fit Schwarzschild template.

To quantify the improvement in the waveform fit, we use the Gaussian log-likelihood
\begin{equation}
\ln\mathcal{L}
=
-\frac{1}{2}
\langle d-h,d-h\rangle_c,
\label{eq:gaussian_log_likelihood}
\end{equation}
where $d$ is the data and $h$ is the template waveform. The noise-weighted product is defined in Eq.~\eqref{eq:faithfulness}. We use a zero-noise injection, $d=h_{\rm inj}$, so that an exact match to the injection gives $\ln\mathcal{L}=0$ up to the parameter-independent normalization.

For the same one-year KS injection, the Schwarzschild waveform with the source parameters fixed to their injected values gives
\[
\ln\mathcal L_{\rm Schw}^{\rm fixed}
\simeq -778.7 .
\]
Jointly varying $(M,\mu,p_0,e_0)$, we find a Schwarzschild template with
\[
\ln\mathcal L_{\rm Schw}^{\rm best\text{-}fit}
\simeq -1.75\times10^{-4},
\]
very close to the injected KS waveform. Thus, most of the waveform difference found in the fixed-parameter comparison can be absorbed by correlated changes in the mass and initial orbital parameters.

\subsection{Bayesian Parameter Estimation}
\label{subsec:ks_posterior}
We now perform Bayesian parameter estimation within the KS model, allowing the deformation parameter and the four source parameters to vary simultaneously.
The inference parameter vector is
\begin{equation}
\boldsymbol{\theta}_{\rm KS}
=
\left(
\epsilon_{\rm KS},
M,
\mu,
p_0,
e_0
\right).
\label{eq:ks_parameter_vector}
\end{equation}
For data $d$, the posterior distribution is
\begin{equation}
p(\boldsymbol{\theta}_{\rm KS}\mid d)
\propto
\mathcal{L}(d\mid\boldsymbol{\theta}_{\rm KS})
\,
\pi(\boldsymbol{\theta}_{\rm KS}),
\label{eq:ks_posterior}
\end{equation}
where $\mathcal{L}$ is the likelihood defined in the previous subsection and $\pi$ denotes the prior.

We use a one-year zero-noise injection scaled to an SNR of $\rho=30$. The same amplitude scaling factor is applied to all template waveforms.
The prior ranges and injected values are listed in Table~\ref{tab:ks_bayesian_priors}.
We use uniform priors for all five parameters.
The posterior distributions are sampled with the \textsc{Nessai} nested-sampling algorithm~\cite{Williams2021Nessai} in the \textsc{Bilby} framework~\cite{Ashton2019Bilby}.

\begin{table}[htbp]
\centering
\caption{
Uniform prior ranges and injected parameter values used in the five-parameter Bayesian analysis of the KS model.
}
\label{tab:ks_bayesian_priors}
\begin{tabular}{llll}
\hline
Parameter & Prior & Range & Injection value \\
\hline
$\epsilon_{\rm KS}$ & Uniform & $[0,\;2\times10^{-3}]$ & $10^{-4}$ \\
$p_0$ & Uniform & $[9.9995,\;10.0025]$ & $10$ \\
$e_0$ & Uniform & $[0.0985,\;0.1005]$ & $0.1$ \\
$M$ & Uniform & $[999700,\;1000300]\,M_\odot$ & $10^6M_\odot$ \\
$\mu$ & Uniform & $[9.98,\;10.02]\,M_\odot$ & $10M_\odot$ \\
\hline
\end{tabular}
\end{table}

For visualization, we express the sampled parameters as offsets from their injected values,
\begin{equation}
\Delta\theta_i
\equiv
\theta_i-\theta_{i,\rm inj},
\label{eq:parameter_offsets}
\end{equation}
so that the injection corresponds to $\Delta\theta_i=0$ for all
parameters.

Fisher-matrix methods are commonly used to estimate parameter uncertainties in high-SNR analyses~\cite{Fu2025}. For comparison, we evaluate a five-parameter Fisher matrix using the same injection and observational setup as the Bayesian analysis.

\begin{figure}[htbp]
    \centering
    \includegraphics[width=0.96\linewidth]
    {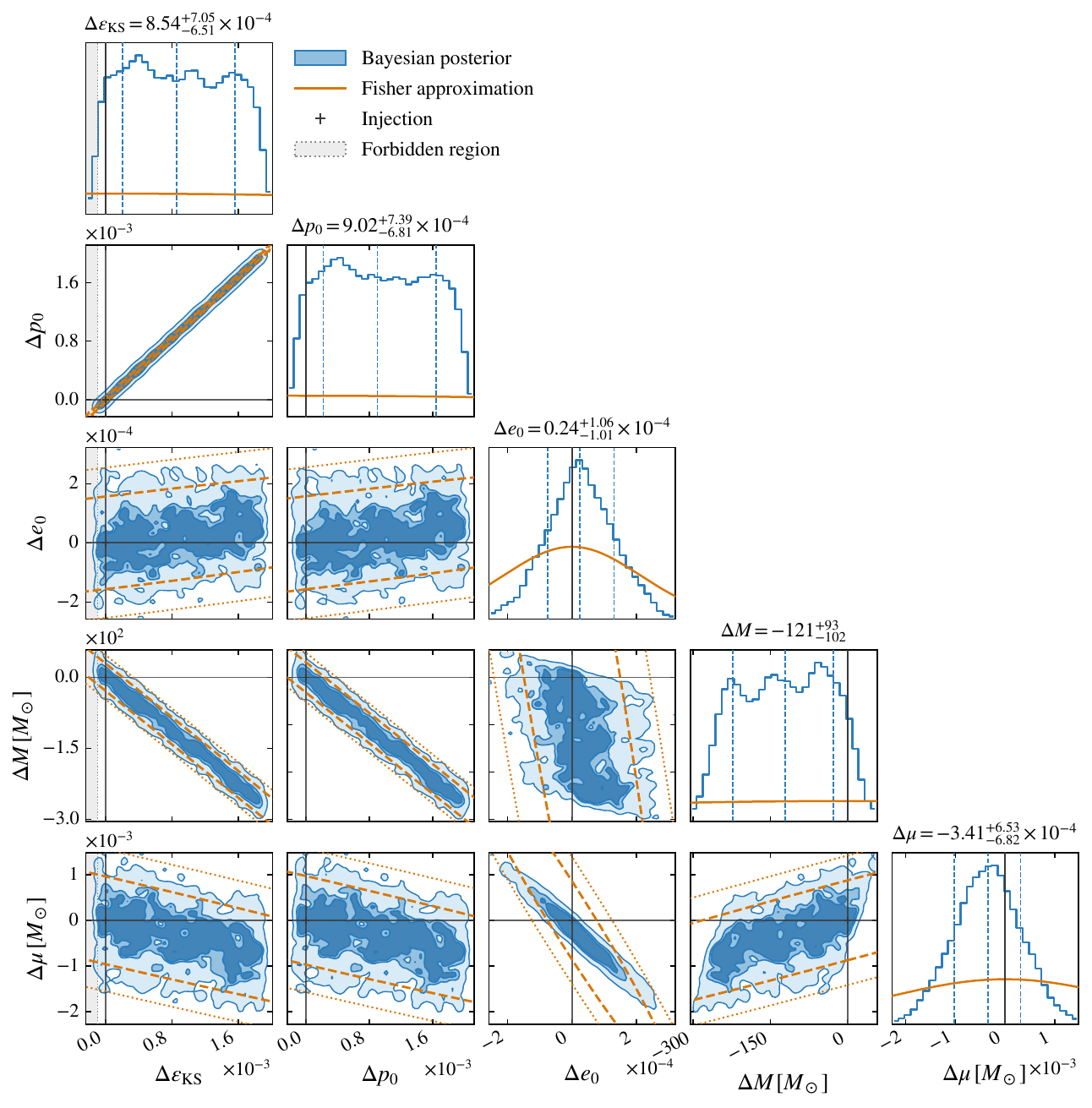}
    \caption{ Comparison of the five-parameter Bayesian posterior with the Fisher-matrix Gaussian approximation for the one-year KS injection at signal-to-noise ratio $\rho=30$.
    The parameters are shown as offsets from their injected values, $(\Delta\epsilon_{\rm KS},\Delta p_0,\Delta e_0,\Delta M,\Delta\mu)$.
    The blue histograms in the diagonal panels show the one-dimensional marginalized posterior distributions, with vertical dashed lines marking the 16th, 50th, and 84th percentiles.
    The dark and light blue regions in the off-diagonal panels show the 68\% and 95\% credible regions, respectively.
    The orange solid curves in the diagonal panels show the one-dimensional marginalized Fisher Gaussian distributions, while the orange dashed and dotted curves in the off-diagonal panels show the Fisher 68\% and 95\% contours, respectively.
    Black lines and crosses mark the injection, and the gray shaded region marks $\epsilon_{\rm KS}<0$.
}
\label{fig:ks_posterior_corner_365d}
\end{figure}

Figure~\ref{fig:ks_posterior_corner_365d} compares the one-year Bayesian posterior with the Gaussian contours derived from the Fisher matrix. The posterior exhibits strong correlations between $\epsilon_{\rm KS}$ and the source parameters, especially $p_0$ and $M$, as quantified below.

In terms of the plotted offset, we obtain $\Delta\epsilon_{\rm KS}=8.54^{+7.05}_{-6.51}\times10^{-4}$, where the quoted uncertainties denote the 16\%--84\% credible interval. The posterior standard deviation is approximately $\sigma_{\epsilon_{\rm KS}}^{\rm post}\simeq5.79\times10^{-4}$, while a uniform distribution over the adopted prior range $\epsilon_{\rm KS}\in[0,2\times10^{-3}]$ has $\sigma_{\epsilon_{\rm KS}}^{\rm prior}\simeq5.77\times10^{-4}$. The small difference between these widths shows that, under the waveform model, SNR, and priors adopted here, the one-year data provide little additional marginalized constraint on $\epsilon_{\rm KS}$.

Among the four source parameters, $p_0$ has the strongest posterior correlation with $\epsilon_{\rm KS}$,
\begin{equation}
{\rm corr}(\epsilon_{\rm KS},p_0)
\simeq 0.99954 .
\end{equation}
This appears as a narrow elongated structure in the $(\epsilon_{\rm KS},p_0)$ plane.

The posterior also shows a strong anticorrelation between $\epsilon_{\rm KS}$ and the central black-hole mass $M$,
\begin{equation}
{\rm corr}(\epsilon_{\rm KS},M)
\simeq -0.97493 .
\end{equation}
These correlations indicate strong degeneracies of $\epsilon_{\rm KS}$ with both $p_0$ and $M$, consistent with the waveform compensation found in Sec.~\ref{subsec:parameter_compensation}.

\subsection{Bayesian Model Comparison}
\label{subsec:model_comparison}
The posterior analysis in the previous subsection addresses how well the KS deformation parameter can be constrained within the KS model.
Another question is whether the data provide a preference for the KS model over the Schwarzschild model after the parameters are marginalized.
We address this question using the Bayesian evidence.

For a model $\mathcal M$, the evidence is
\begin{equation}
Z_{\mathcal M}
=
\int
\mathcal L
\left(
d\mid\boldsymbol{\theta}_{\mathcal M},\mathcal M
\right)
\pi
\left(
\boldsymbol{\theta}_{\mathcal M}\mid\mathcal M
\right)
\,d\boldsymbol{\theta}_{\mathcal M},
\label{eq:bayesian_evidence}
\end{equation}
where $\boldsymbol{\theta}_{\mathcal M}$ denotes the parameters of the
model.
We compare the KS and Schwarzschild models through the log Bayes factor
\begin{equation}
\ln B_{\rm KS,Schw}
=
\ln Z_{\rm KS}
-
\ln Z_{\rm Schw}.
\label{eq:bayes_factor}
\end{equation}
Positive values favor the KS model relative to Schwarzschild, while negative values favor the Schwarzschild model.
Values of $\ln B_{\rm KS,Schw}$ close to zero correspond to comparable Bayesian support for the two models.

The parameter vectors are
\begin{equation}
\boldsymbol{\theta}_{\rm KS}
=
(\epsilon_{\rm KS},M,\mu,p_0,e_0),
\qquad
\boldsymbol{\theta}_{\rm Schw}
=
(M,\mu,p_0,e_0).
\label{eq:model_parameter_vectors}
\end{equation}
The two models use identical uniform priors for the four shared parameters $(M,\mu,p_0,e_0)$, with ranges listed in
Table~\ref{tab:ks_bayesian_priors}. The KS model additionally uses a uniform prior $\epsilon_{\rm KS}\in[0,2\times10^{-3}]$.

For a 90-day KS injection with the parameters given in Eq.~\eqref{eq:ks_reference_injection}, two independent evaluations of the Bayesian evidences yield
\begin{equation}
\ln B_{\rm KS,Schw}\simeq -0.063,
\qquad
\ln B_{\rm KS,Schw}\simeq -0.366.
\end{equation}
Both values are close to zero and provide no meaningful preference for either model under the adopted priors.

\section{Conclusions}
\label{sec:conclusion}

In this work, we investigated the effects of the KS quantum deformation on eccentric EMRIs and their GW signals. We obtained the orbital frequencies using large-$p$ expansions of the radial-period integrands and combined them with orbit-averaged quadrupole fluxes to determine the adiabatic orbital evolution. Using the resulting evolution and accumulated phases, we
constructed eccentric EMRI waveforms with the low-frequency LISA response $h_{\rm I}$. We then examined the KS--Schwarzschild differences through fixed-parameter signal comparisons, Bayesian parameter estimation, and Bayesian model comparison.

The KS deformation modifies both the orbital frequencies and the long-term inspiral trajectory. In the weak-deformation regime, the accumulated azimuthal dephasing scales approximately as $\hat a^2$. The direct frequency shift dominates at early times, while the contribution from the difference between the KS and Schwarzschild inspiral trajectories grows during the evolution. For $\hat a=0.01$, the trajectory-shift contribution accounts for
approximately $69\%$ of the final azimuthal dephasing for both $e_0=0.01$ and $e_0=0.1$.

For $e_0=0.1$ and the reference signal-to-noise ratio $\rho=30$, the one-year faithfulness falls below the reference threshold $\mathcal F_{\rm thr}\simeq0.9961$ near $\hat a\simeq3.6\times10^{-3}$. This fixed-parameter result cannot constrain the KS deformation when the source parameters are allowed to vary.

For the one-year KS injection, the Schwarzschild template with source parameters fixed to their injected values gives $\ln\mathcal L\simeq-778.7$. Varying $(M,\mu,p_0,e_0)$ improves the
best-fit value to $\ln\mathcal L\simeq-1.75\times10^{-4}$, showing that most of the fixed-parameter signal difference can be absorbed by correlated parameter shifts. The five-parameter KS posterior exhibits strong correlations, with ${\rm corr}(\epsilon_{\rm KS},p_0)\simeq0.99954$ and ${\rm corr}(\epsilon_{\rm KS},M)\simeq-0.97493$. 
The posterior standard deviation of $\epsilon_{\rm KS}$,
$\sigma_{\epsilon_{\rm KS}}^{\rm post}\simeq5.79\times10^{-4}$, is close to the standard deviation of its uniform prior, $\sigma_{\epsilon_{\rm KS}}^{\rm prior}\simeq5.77\times10^{-4}$. 
In the 90-day model comparison, the two log Bayes factors are approximately $-0.063$ and $-0.366$, providing no meaningful preference for either model under the adopted priors.

Overall, the KS correction can produce appreciable signal differences, but these differences can be largely compensated by changes in the source parameters. Our results use orbit-averaged quadrupole fluxes, an approximate eccentric waveform, and a low-frequency LISA response. More accurate fluxes and waveforms, a broader source-parameter space, and more realistic noise
realizations are needed to determine whether these degeneracies persist in a more complete LISA analysis.

\begin{acknowledgments}
This work is supported by the National Natural Science Foundation of China Grants No.~12405074, 12505078, 12505086.

\end{acknowledgments}

\bibliography{references}

\end{document}